\documentclass[journal]{IEEEtran}

\usepackage{amsmath,amssymb,amsfonts,amsthm}
\usepackage{bm}
\usepackage{graphicx}
\usepackage{booktabs}
\usepackage{makecell}
\usepackage{url}
\usepackage{cite}

\usepackage[hidelinks]{hyperref}

\DeclareMathOperator{\sg}{sg}

\newcommand{\CVaR}{\mathrm{CVaR}}
\newcommand{\VLB}{\mathrm{VLB}}
\newcommand{\PM}{E2E-MSDL}



\makeatletter
\g@addto@macro\normalsize{%
  \setlength\abovedisplayskip{3pt plus 1pt minus 1pt}%
  \setlength\belowdisplayskip{3pt plus 1pt minus 1pt}%
  \setlength\abovedisplayshortskip{0pt plus 1pt}%
  \setlength\belowdisplayshortskip{2pt plus 1pt minus 1pt}}

\def\section{\@startsection{section}{1}{\z@}{1.6ex plus 0.5ex minus 0.5ex}%
{0.5ex plus 0.3ex minus 0ex}{\normalfont\normalsize\centering\scshape}}
\def\subsection{\@startsection{subsection}{2}{\z@}{1.4ex plus 0.5ex minus 0.5ex}%
{0.4ex plus 0.3ex minus 0ex}{\normalfont\normalsize\itshape}}

\makeatother

\begin{document}
\bstctlcite{IEEEexample:BSTcontrol}

\title{Regulation-Constrained Multi-Stage Stochastic Decision Learning for Strategic Retailers}

\author{Murari~Jha and~Ankit~Singhal,~\IEEEmembership{Member,~IEEE}%
}

\maketitle

\begin{abstract}
In decentralized markets, strategic retailers arbitrage multi-stage auctions under regulatory mandates while exploiting imbalance incentives. This letter proposes \PM, an end-to-end multi-stage stochastic decision-learning formulation that integrates multi-stage forecasting under uncertainty with sequential procurement optimization. Stage~0 learns risk-averse weeks-ahead forward hedges; Stage~1 uses a bi-directional day-ahead neural forecaster to optimize bids across five conventional and green spot markets; Stage~2 uses a strictly causal intraday neural forecaster to adjust two-way real-time bids around locked day-ahead schedules; and Stage~3 evaluates final settlement cost under regulatory rules and $\CVaR_{0.95}$ tail risk. Formulating Stages~1 and~2 as chained, differentiable quadratic programs with Karush--Kuhn--Tucker backpropagation lets Stage-3 settlement losses train upstream forecasters and forward hedges jointly for downstream profit rather than point accuracy alone. Across 315 out-of-sample days on the Indian Energy Exchange data, \PM~outperforms the scenario tree, stochastic dual dynamic programming, predict-then-optimize, and deep reinforcement learning.
\end{abstract}

\begin{IEEEkeywords}
Decision-focused learning, Deep Learning, Differentiable Optimization, Multi-stage Stochastic Decision Making, Strategic bidding.
\end{IEEEkeywords}

\section{Introduction}
\IEEEPARstart{I}{n} decentralized markets, a retailer can strategically arbitrage through weekly-monthly forward, multi-product (conventional and green) in day-ahead (DAM) and real-time market (RTM) in a way that it can also exploit imbalance arbitrage via inc-dec gaming in frequency or imbalance-linked Deviation Settlement Mechanism (DSM) and meet regulatory compliance such as renewable, storage, and recently flexibility procurement targets (RPO) each financial year \cite{4956964,7812760}.
\newline
Historically, procurement optimization problems have been solved using linear or mixed-integer linear programs~(MILPs) over point forecasts, classical scenario-tree multi-stage stochastic programming~(MSSP), and stochastic dual dynamic programming~(SDDP)~\cite{7812760}. Because scenario trees scale poorly across multi-stages and multi-market floors, later approaches include Predict-then-Optimize~(PTO) and approximate sequential dispatch through deep reinforcement learning~(RL)~\cite{chen2022rl}. However, the decoupled PTO method ignores downstream portfolio settlement asymmetries and regulatory rules, while RL also struggles to maintain dynamic load-covering balance, portfolio ramp limits, and regulatory rules. More recently, differentiable optimization frameworks solve inner convex subproblems using interior-point solvers and backpropagate exact KKT sensitivities into upstream predictors~\cite{donti2017task,amos2017optnet,agrawal2019differentiable,persak2024decision}. Following this paradigm, \PM~solves its sequential market-clearing QPs exactly using Clarabel KKT while training all upstream hedging and forecasting layers end-to-end under empirical $\CVaR_{0.95}$ risk and regulatory rules.

\emph{Literature Survey:} In task-based stochastic learning, Donti et al.~\cite{donti2017task} embedded a differentiable quadratic program within a neural forecasting loop for single-stage power scheduling under load uncertainty, modeling forecast errors as parametric Gaussians under smooth operational penalties. Related work established convex regret surrogates and formal guarantees for predict-then-optimize pipelines~\cite{mandi2024decision}, while broadening implicit KKT differentiation to quadratic layers~(\texttt{OptNet}~\cite{amos2017optnet}), trajectory-coupled control~(\texttt{Differentiable MPC}~\cite{amos2018differentiable}), and disciplined conic programs~(\texttt{CvxpyLayers}~\cite{agrawal2019differentiable}). In power systems, Sang et al.~\cite{sang2022electricity} trained price forecasters end-to-end for storage arbitrage, and Wahdany et al.~\cite{wahdany2023more} differentiated wind forecasts through KKT economic dispatch. To handle temporal coupling, Per{\v{s}}ak and Anjos~\cite{persak2024decision} recently chained recurrent KKT layers across homogeneous horizons.

\emph{Contributions:} Extending single-stage and single-timescale recurrent DFL~\cite{donti2017task,persak2024decision}, this letter makes three contributions: (i)~a four-stage coupled KKT framework chaining static hedging, $D{-}1$ five spot multi-market product scheduling, and causal $T{-}1\text{ h}$ two-way recourse via locked commitments~$Q_{\mathrm{locked}}$; (ii)~ Comparison of proposed distribution-free empirical $\CVaR_{0.95}$ risk embedded with smooth frequency-linked imbalance inc-dec direction ($\mathcal{R}_{\mathrm{dir}}$) and volume-limit band ($\mathcal{R}_{\mathrm{band}}$) regulatory rules \cite{cerc2024dsm} with parametric Gaussian error \cite{donti2017task}; and (iii)~Model performance evaluation on real-world data of Indian exchange \cite{iexindia} and an Indian retailer.

\section{Proposed Multi-Stage \PM~Formulation}

\begin{figure*}[!t]
\centering
\includegraphics[width=\textwidth]{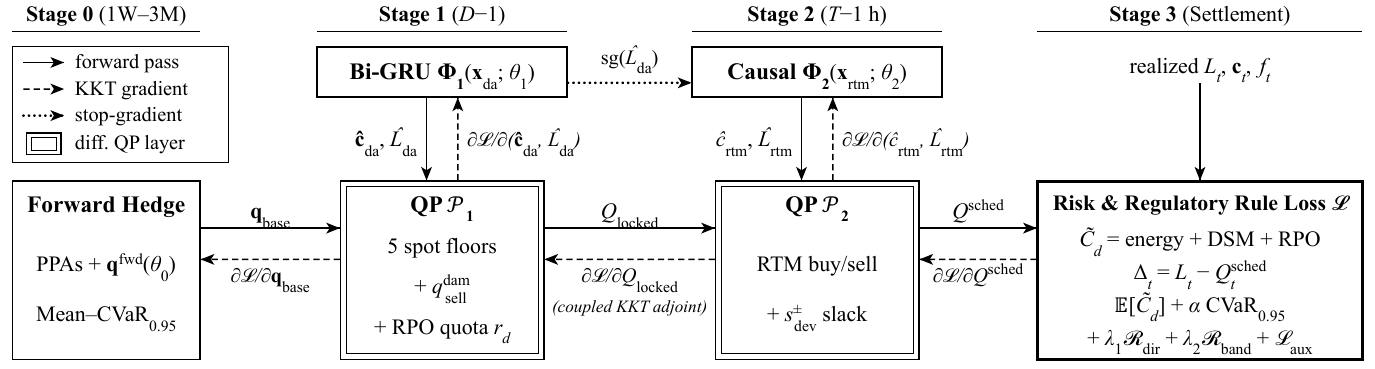}
\caption{\PM{} architecture. Solid arrows: causal forward pass. Dashed arrows: implicit KKT gradients along each reversed edge. Dotted arrow: stop-gradient. Double-bordered blocks are differentiable QP layers.}
\label{fig:arch}
\end{figure*}

Consider each operating day $d$ divided into $T = 96$ 15-minute intervals ($\Delta\tau = 0.25\text{ h}$), where $L_t$, $\mathbf{c}_t$, and $f_t$ denote the realized load, clearing prices, and grid frequency at block $t$. Building on differentiable convex optimization layers~\cite{donti2017task,amos2018differentiable,agrawal2019differentiable,persak2024decision}, \PM~couples four chronological stages into an end-to-end trainable pipeline (Fig.~\ref{fig:arch}).

\subsection{Chronological Forecast \& Decision Cascade (Stages 0--2)}

\subsubsection*{Stage 0 (Weeks-Ahead Forward Hedging)}
Weeks ahead of delivery, Stage~0 adds constant conventional and green forward strip capacities atop existing PPAs via learnable weights $\theta_0$ and contract liquidity limits $\bar{\mathbf{q}}$:
\begin{equation}
\begin{aligned}
\mathbf{q}^{\mathrm{fwd}}(\theta_0) &= \bar{\mathbf{q}} \odot \sigma(\theta_0), \\
\mathbf{q}_{\mathrm{base}} &= \mathbf{q}_{\mathrm{ppa}} + \mathbf{q}^{\mathrm{fwd}}(\theta_0),
\end{aligned}
\label{eq:stage0}
\end{equation}
where $\sigma(\cdot)$ denotes the logistic sigmoid.

\subsubsection*{Stage 1 (Day-Ahead Scheduling QP $\mathcal{P}_1$)}
At day-ahead gate closure, bidirectional GRU $\Phi_1(\mathbf{x}_{\mathrm{da}}; \theta_1)$ forecasts five-floor spot prices $\hat{\mathbf{c}}_{\mathrm{da}}$, expected real-time price $\hat{c}_{\mathrm{rtm}}^{\mathrm{est}}$, and load $\hat{L}_{\mathrm{da}}$. Given base supply $\mathbf{q}_{\mathrm{base}}$ and daily green quota $r_d = \rho_{\mathrm{rpo}}\Delta\tau\sum_t \hat{L}_{\mathrm{da},t}$, $\mathcal{P}_1$ optimizes day-ahead purchases $\mathbf{q}_{\mathrm{da}}$, surplus sales $q_{\mathrm{sell}}^{\mathrm{dam}}$, look-ahead recourse $q_{\mathrm{plan}}^{\mathrm{buy/sell}}$, and renewable slack $s_{\mathrm{rpo}}$ (collected in $\mathbf{q}_1$):
\begin{equation}
\begin{aligned}
\min_{\mathbf{q}_1 \ge 0} \;\;& \Delta\tau\sum_{t=1}^T \Big(\hat{\mathbf{c}}_{\mathrm{da},t}^\top \mathbf{q}_{\mathrm{da},t} - 0.92\,\hat{c}_{\mathrm{dam},t}\,q_{\mathrm{sell},t}^{\mathrm{dam}}\Big) \\
&\quad + \Delta\tau\sum_{t=1}^T \Big(\hat{c}_{\mathrm{rtm},t}^{\mathrm{est}}\,q_{\mathrm{plan},t}^{\mathrm{buy}} + 0.05\,q_{\mathrm{plan},t}^{\mathrm{sell}}\Big) \\
&\quad + \rho_{\mathrm{rec}}\,s_{\mathrm{rpo}} + \frac{\epsilon}{2}\|\mathbf{q}_1\|_2^2,
\end{aligned}
\label{eq:stage1}
\end{equation}
subject to load coverage~($\hat{L}_{\mathrm{da},t}$), liquidity caps, inter-block step-change bounds, $q_{\mathrm{sell},t}^{\mathrm{dam}} \le q_{\mathrm{base},c,t}$, and quota $r_d$ ($\epsilon > 0$ enforces strong convexity). Solving~\eqref{eq:stage1} locks Stage~2's physical commitment:
\begin{equation}
Q_{\mathrm{locked},t} = \mathbf{1}^\top \mathbf{q}_{\mathrm{da},t}^\star + q_{\mathrm{base},t} - q_{\mathrm{sell},t}^{\mathrm{dam}\star}.
\label{eq:qlocked}
\end{equation}

\subsubsection*{Stage 2 (Intraday Causal Recourse QP $\mathcal{P}_2$)}
One hour before delivery~($T{-}1\text{ h}$), a strictly unidirectional GRU $\Phi_2(\mathbf{x}_{\mathrm{rtm}}; \theta_2)$ reads live lagged telemetry $\mathbf{x}_{\mathrm{rtm}}$ and detached day-ahead load $\sg(\hat{L}_{\mathrm{da}})$ (preventing intraday feedback on Stage~1) to predict real-time price $\hat{c}_{\mathrm{rtm}}$, load $\hat{L}_{\mathrm{rtm}}$, and auxiliary frequency. Stage~2 then schedules real-time purchases $q_{\mathrm{rtm}}^{\mathrm{buy}}$ and sales $q_{\mathrm{rtm}}^{\mathrm{sell}}$ around $Q_{\mathrm{locked}}$:
\begin{equation}
\begin{aligned}
\min_{\mathbf{q}_2 \ge 0} \;\;& \Delta\tau\sum_{t=1}^T \hat{c}_{\mathrm{rtm},t}\big(q_{\mathrm{rtm},t}^{\mathrm{buy}} - 0.7\,q_{\mathrm{rtm},t}^{\mathrm{sell}}\big) \\
&\quad + \Delta\tau\,\rho_s\sum_{t=1}^T \big(s_{\mathrm{dev},t}^+ + s_{\mathrm{dev},t}^-\big) + \frac{\epsilon}{2}\|\mathbf{q}_2\|_2^2,
\end{aligned}
\label{eq:stage2}
\end{equation}
subject to $Q_{\mathrm{locked},t} + q_{\mathrm{rtm},t}^{\mathrm{buy}} - q_{\mathrm{rtm},t}^{\mathrm{sell}} + s_{\mathrm{dev},t}^+ - s_{\mathrm{dev},t}^- = \hat{L}_{\mathrm{rtm},t}$, non-short-selling $q_{\mathrm{rtm},t}^{\mathrm{sell}} \le Q_{\mathrm{locked},t}$, liquidity bounds, and step-change limits, where slacks $s_{\mathrm{dev}}^{\pm}$ guarantee feasibility and net supply $Q_t^{\mathrm{sched}} = Q_{\mathrm{locked},t} + q_{\mathrm{rtm},t}^{\mathrm{buy}\star} - q_{\mathrm{rtm},t}^{\mathrm{sell}\star}$ yields deviation $\Delta_t = L_t - Q_t^{\mathrm{sched}}$. Internal resale haircuts ($0.92$ DA, $0.7$ RTM) and normalized look-ahead sale friction ($0.05$) suppress wash trading under forecast uncertainty while Stage~3 settles at exact clearing prices.

\subsection{Tail-Risk Settlement Under Regulatory Rules (Stage 3)}
At Stage~3, realized procurement cash flows and statutory penalties form the normalized daily cost $\tilde{C}_d$, using smooth surrogates during backpropagation and exact discontinuous tariffs at test evaluation. We jointly train $(\theta_0, \theta_1, \theta_2)$ by minimizing expected cost, tail risk~($\CVaR_{0.95}$), two compliance barriers, and forecast-calibration anchors $\mathcal{L}_{\mathrm{aux}}$:
\begin{equation}
\begin{aligned}
\mathcal{L} &= \mathbb{E}_d[\tilde{C}_d] + \alpha\,\CVaR_{0.95}(\tilde{C}_d) \\
&\quad + \lambda_1\mathcal{R}_{\mathrm{dir}} + \lambda_2\mathcal{R}_{\mathrm{band}} + \mathcal{L}_{\mathrm{aux}},
\end{aligned}
\label{eq:loss}
\end{equation}
where $\mathrm{sp}(u) = \ln(1 + e^u)$, $|\Delta|_\delta = \sqrt{\Delta^2 + 10^{-4}}$, and $\VLB_{1,t} = \min(0.10\,[Q_t^{\mathrm{sched}}]_+, 100)$ define the frequency-directional and volume-limit penalties:
\begin{align}
\mathcal{R}_{\mathrm{dir}} &= \mathbb{E}_{d,t}\!\left[\mathrm{sp}\big(\beta\,\Delta_{d,t}(50 - f_{d,t})\big)^2\right], \label{eq:rdir} \\
\mathcal{R}_{\mathrm{band}} &= \mathbb{E}_{d,t}\!\left[\mathrm{sp}\big(\gamma\,(|\Delta_{d,t}|_{\delta} - \VLB_{1,d,t})\big)^2\right]. \label{eq:rband}
\end{align}

\subsection{Coupled Two-Stage KKT Differentiation}
Because $\epsilon > 0$ enforces strong convexity and slacks guarantee feasibility, both QPs yield invertible KKT systems differentiated via Clarabel~\cite{agrawal2019differentiable}. Gradients propagate backward from~\eqref{eq:loss} through $\mathcal{P}_2$, across $Q_{\mathrm{locked}}$, and into Stage-1 inputs $\psi_1 = (\hat{\mathbf{c}}_{\mathrm{da}}, \hat{L}_{\mathrm{da}}, \mathbf{q}_{\mathrm{base}})$ and $\theta_0$:
\begin{equation}
\begin{aligned}
\frac{\mathrm{d}\mathcal{L}}{\mathrm{d}\psi_1} &= \Big(\frac{\partial \mathcal{L}}{\partial \mathbf{q}_1^\star} + \frac{\partial \mathcal{L}}{\partial Q^{\mathrm{sched}}}\,\frac{\partial Q^{\mathrm{sched}}}{\partial \mathbf{q}_2^\star} \\
&\qquad \times \frac{\partial \mathbf{q}_2^\star}{\partial Q_{\mathrm{locked}}}\,\frac{\partial Q_{\mathrm{locked}}}{\partial \mathbf{q}_1^\star}\Big)\frac{\partial \mathbf{q}_1^\star}{\partial \psi_1} + \frac{\partial \mathcal{L}}{\partial \psi_1},
\end{aligned}
\label{eq:kkt_chain}
\end{equation}
so imbalance costs and $\VLB$ barriers directly shape day-ahead bids and forward hedges without solver unrolling.

\section{Case Study}\label{sec:results}

\emph{Data and simulation setup:} This study used IEX data for the retailer's bidding area~\cite{iexindia}, Delhi utility load and weather, and grid frequency (April~2022--March~2026), split chronologically with 7-day purge gaps into 978 training, 56 validation, and 315 test days (April~2025--March~2026). Existing PPAs supply 500\,MW conventional (3{,}800\,INR/MWh) and 150\,MW green power (3{,}200\,INR/MWh) under a 35\% RPO target. \PM{} uses $\alpha=0.25$, $\lambda_1=0.5$, $\lambda_2=0.25$, $\beta=\gamma=0.05$, and $\epsilon=10^{-3}$ (Adam, batch size 16; 10 warm-start + 25 end-to-end epochs).

\emph{Benchmarks:} All methods share the same features, PPA and forward portfolio, market liquidity caps, inter-block step-change bounds, and exact DSM \& RPO rules~\cite{cerc2024dsm}: (i)~\emph{Oracle}, a hindsight LP lower bound; (ii)~\emph{SDDP} (four 6-h stages, three Markov price regimes, cumulative RPO state) and (iii)~\emph{MSSP-Tree} ($3{\times}2$ k-means scenario tree)~\cite{7812760}; (iv)~\emph{PTO-GRU} (MSE-trained $\Phi_1,\Phi_2$ feeding $\mathcal{P}_1$--$\mathcal{P}_2$)~\cite{mandi2024decision}; (v)~\emph{Deep RL (PPO)} (two-stage actor--critic trained on settlement cost)~\cite{chen2022rl}; and (vi)~\emph{E2E-MSDL-Gauss}, replacing Stage~3's empirical tail with~\cite{donti2017task} via a $\Phi_2$ load-error std.\ head, Gauss--Hermite quadrature, and closed-form $\CVaR_{0.95}=\mu+\kappa_{0.95}\sigma$. Learned methods (iv)--(vi) and \PM{} are trained over seeds 42--44.

\begin{table}[!t]
\centering
\caption{Out-of-Sample Results on 315 Test Days (Learned Methods: Mean $\pm$ Std Over Seeds 42--44)}
\label{tab:main}
\footnotesize
\setlength{\tabcolsep}{2.2pt}
\resizebox{\columnwidth}{!}{%
\begin{tabular}{@{}lcccccc@{}}
\toprule
Method & \makecell{Cost\\(cr/day)} & \makecell{Regret\\(\%)} & \makecell{CVaR$_{0.95}$\\(cr)} & \makecell{VLB(1)\\viol.\ (\%)} & \makecell{RPO\\(\%)} & \makecell{Time\\(ms/day)} \\
\midrule
Oracle (hindsight) & 14.16 & 0.0 & 25.32 & 0.0 & 100.0 & 25.9 \\
\midrule
SDDP & 17.35 & 22.6 & 27.40 & 22.8 & 99.4 & 72.1 \\
PTO-GRU & 17.45$\pm$0.09 & 23.3$\pm$0.6 & 27.83$\pm$0.08 & 24.9$\pm$1.7 & 98.7$\pm$0.3 & 25.1 \\
Deep RL (PPO) & 17.56$\pm$0.01 & 24.0$\pm$0.1 & 28.25$\pm$0.22 & 26.3$\pm$1.4 & 99.5$\pm$0.2 & $<$0.1 \\
MSSP-Tree & 19.17 & 35.4 & 29.23 & 80.3 & 98.3 & 111.2 \\
E2E-MSDL-Gauss & 16.42$\pm$0.09 & 16.0$\pm$0.6 & \textbf{26.98$\pm$0.60} & 23.0$\pm$3.2 & 99.1$\pm$0.2 & 7.8 \\
\midrule
\textbf{E2E-MSDL (proposed)} & \textbf{16.38$\pm$0.11} & \textbf{15.7$\pm$0.8} & 26.99$\pm$0.30 & 27.1$\pm$1.0 & 99.1$\pm$0.1 & 6.3 \\
\quad w/o $\mathcal{R}_{\mathrm{dir}},\mathcal{R}_{\mathrm{band}}$ & 16.40$\pm$0.10 & 15.8$\pm$0.7 & 27.37$\pm$0.26 & 37.2$\pm$4.8 & 99.0$\pm$0.4 & 6.2 \\
 
\bottomrule
\end{tabular}}\\[2pt]
\parbox{\columnwidth}{\scriptsize 1~crore (cr) $=10^{7}$~INR. Regret: excess cost over the oracle. VLB(1) viol.: share of blocks with $|\Delta_t|>\VLB_{1,t}$. Last row: \PM{} with $\lambda_1=\lambda_2=0$. Bold: best causal value.}
\end{table}

\begin{figure}[!t]
\centering
\includegraphics[width=\columnwidth]{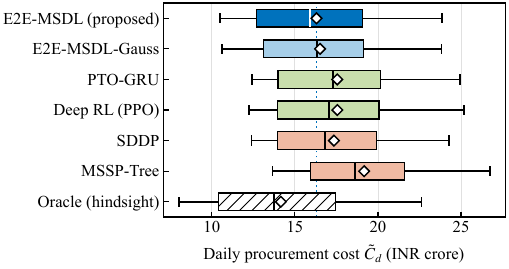}
\caption{Daily procurement cost $\tilde{C}_d$ on the 315 test days (seed 42). Box: interquartile range; whiskers: 5th--95th percentiles; vertical line: median; $\diamond$: mean; dotted line: mean of \PM.}
\label{fig:cost}
\end{figure}

\emph{Benchmark comparison:} \PM{} achieves the lowest causal mean cost (INR~16.38~cr/day) and regret (15.7\%) (Table~\ref{tab:main}), saving INR~0.97--2.79~cr/day (5.6--14.6\%) with lower tail risk than SDDP, MSSP-Tree, PTO-GRU, and PPO while shifting the entire cost distribution leftward (Fig.~\ref{fig:cost}). On seed~42, paired daily savings reach INR~1.05~cr over SDDP, 1.25 over PTO-GRU and PPO, and 2.87 over MSSP-Tree, winning on 85--99\% of days (Wilcoxon $p<10^{-33}$; 95\% bootstrap CIs exclude zero). Because PTO-GRU shares identical forecasters and QPs, the 7.6-point regret gap isolates the value of KKT backpropagation~\eqref{eq:kkt_chain}. Coarse scenario discretization limits SDDP and MSSP-Tree across coupled spot markets and 96 blocks, while unconstrained PPO fails to outperform PTO-GRU.

\emph{Empirical CVaR vs.\ parametric Gaussian error:} E2E-MSDL-Gauss attains nearly identical mean cost (16.42$\pm$0.09 vs.\ 16.38$\pm$0.11~cr/day) and $\CVaR_{0.95}$ (26.98$\pm$0.60 vs.\ 26.99$\pm$0.30~cr), winning on one of three seeds. However, right-skewed daily costs (skewness 0.55--0.72) cause the Gaussian closed form to understate realized $\CVaR_{0.95}$ by INR~1.4--1.8~cr, doubling $\CVaR_{0.95}$ seed spread and tripling VLB(1) violation spread (3.2\% vs.\ 1.0\%, despite lower mean violations of 23.0\% vs.\ 27.1\%). Empirical $\CVaR_{0.95}$ requires neither distributional assumptions nor a variance head and yields a more repeatable tail.

\emph{Regulatory Rule Regularization:} Removing ($\lambda_1=\lambda_2=0$) raises VLB(1) violations from 27.1\% to 37.2\% of blocks with a minor increase in mean cost (16.40 versus 16.38~crore/day). With the regulatory rules, \PM{} violates VLB(1) about as often as PTO-GRU and PPO (24.9--26.3\%) and more often than SDDP (22.8\%), at INR~0.97--1.18~crore/day lower cost.

\section{Conclusion}\label{sec:concl}
This letter coupled weeks-ahead hedging, day-ahead scheduling, and causal intraday recourse via KKT backpropagation to train a strategic retailer's procurement pipeline directly custom regularized on asymmetric regulatory rules. Across 315 out-of-sample IEX test days, E2E-MSDL lowered daily cost by 5.6–14.6\% against SDDP, MSSP-Tree, PTO-GRU, and PPO, including a 7.6-point regret reduction over the PTO-GRU that isolates the value of end-to-end training. Operating in 6.3 ms/day, it sustained over 99\% RPO compliance, improved cross-seed tail consistency over the parametric Gaussian baseline, and maintained a lower overall cost despite a 22.8\% higher VLB(1) violation rate than the best baseline, showcasing strategic deviations under asymmetric rules results in optimal portfolio. Future work will test the \PM{} framework across other regulatory regimes, including Germany's single-price reBAP settlement (StromNZV/EnWG) and Great Britain's Balancing and Settlement Code (BSC) single imbalance pricing (Ofgem~P305), alongside storage and flexibility obligations.

\bibliographystyle{IEEEtran}
\bibliography{references}

@IEEEtranBSTCTL{IEEEexample:BSTcontrol,
  CTLuse_forced_etal       = "yes",
  CTLmax_names_forced_etal = "3",
  CTLnames_show_etal       = "1",
  CTLuse_url               = "no"
}

@article{7812760,
  author  = {Yang, Jiajia and Zhao, Junhua and Luo, Fengji and Wen, Fushuan and Dong, Zhao Yang},
  title   = {Decision-making for electricity retailers: A brief survey},
  journal = {IEEE Trans. Smart Grid},
  volume  = {9},
  number  = {5},
  pages   = {4140--4153},
  year    = {2018}
}

@article{4956964,
  author  = {Zhang, Qin and Wang, Xifan},
  title   = {Hedge contract characterization and risk-constrained electricity procurement},
  journal = {IEEE Trans. Power Syst.},
  volume  = {24},
  number  = {3},
  pages   = {1547--1558},
  year    = {2009}
}

@article{chen2022rl,
  author  = {Chen, Xin and Qu, Guannan and Tang, Yujie and Low, Steven and Li, Na},
  title   = {Reinforcement learning for selective key applications in power systems: Recent advances and future challenges},
  journal = {IEEE Trans. Smart Grid},
  volume  = {13},
  number  = {4},
  pages   = {2935--2958},
  year    = {2022}
}

@inproceedings{donti2017task,
  author    = {Donti, Priya L. and Amos, Brandon and Kolter, J. Zico},
  title     = {Task-based end-to-end model learning in stochastic optimization},
  booktitle = {Proc. NeurIPS},
  volume    = {30},
  pages     = {5484--5494},
  year      = {2017}
}

@inproceedings{amos2017optnet,
  author    = {Amos, Brandon and Kolter, J. Zico},
  title     = {{OptNet}: Differentiable optimization as a layer in neural networks},
  booktitle = {Proc. ICML},
  pages     = {136--145},
  year      = {2017}
}

@article{persak2024decision,
  author  = {Per{\v{s}}ak, Egon and Anjos, Miguel F.},
  title   = {Decision-focused forecasting: A differentiable multistage optimisation architecture},
  journal = {arXiv:2405.14719},
  year    = {2024}
}

@article{wahdany2023more,
  author  = {Wahdany, Dogan and Schmitt, Carlo and Cremer, Jochen L.},
  title   = {More than accuracy: End-to-end wind power forecasting that optimises the energy system},
  journal = {Electr. Power Syst. Res.},
  volume  = {221},
  pages   = {109384},
  year    = {2023}
}

@article{sang2022electricity,
  author  = {Sang, Linwei and Xu, Yinliang and Long, Huan and Hu, Qinran and Sun, Hongbin},
  title   = {Electricity price prediction for energy storage system arbitrage: A decision-focused approach},
  journal = {IEEE Trans. Smart Grid},
  volume  = {13},
  number  = {4},
  pages   = {2822--2832},
  year    = {2022}
}

@inproceedings{amos2018differentiable,
  author    = {Amos, Brandon and Jimenez Rodriguez, Ivan Dario and Sacks, Jacob and Boots, Byron and Kolter, J. Zico},
  title     = {Differentiable {MPC} for end-to-end planning and control},
  booktitle = {Proc. NeurIPS},
  volume    = {31},
  pages     = {8299--8310},
  year      = {2018}
}

@inproceedings{agrawal2019differentiable,
  author    = {Agrawal, Akshay and Amos, Brandon and Barratt, Shane and Boyd, Stephen and Diamond, Steven and Kolter, J. Zico},
  title     = {Differentiable convex optimization layers},
  booktitle = {Proc. NeurIPS},
  volume    = {32},
  pages     = {9562--9574},
  year      = {2019}
}

@article{mandi2024decision,
  author  = {Mandi, Jayanta and Kotary, James and Berden, Senne and Mulamba, Maxime and Bucarey, Victor and Guns, Tias and Fioretto, Ferdinando},
  title   = {Decision-focused learning: Foundations, state of the art, benchmark and future opportunities},
  journal = {J. Artif. Intell. Res.},
  volume  = {80},
  pages   = {1623--1701},
  year    = {2024}
}

@misc{cerc2024dsm,
  author       = {{Central Electricity Regulatory Commission}},
  title        = { Deviation Settlement Mechanism Regulations},
  howpublished = {Notif. No. L-1/260/2021/CERC, \url{https://cercind.gov.in/2024/draft_reg/Noti30424.pdf}},
  year         = {2024}
}

@misc{iexindia,
  author       = {{Indian Energy Exchange}},
  title        = {{IEX} Market Data Portal},
  howpublished = {\url{https://www.iexindia.com/}},
  year         = {2026}
}

\end{document}